\documentclass[twocolumn, superscriptaddress,aps,pre, 10pt]{revtex4-2}

\usepackage[utf8]{inputenc}
\usepackage{amsfonts}
\usepackage{amsmath}
\usepackage{amssymb}

\usepackage{ulem}
\usepackage[super]{nth}
\usepackage{tabularx}    
\usepackage{multirow}    
\usepackage{longtable}   

\usepackage{booktabs}    
\usepackage[export]{adjustbox}
\usepackage{url}

\usepackage{enumitem}

\usepackage[table]{xcolor}
\usepackage{diagbox}
\usepackage[caption=false]{subfig} 
\usepackage{hyperref} 

\newlength{\oldarw}
\newcommand{\thickhline}{\noalign{\global\arrayrulewidth=1.5pt}\hline\noalign{\global\arrayrulewidth=\oldarw}}

\makeatletter
\let\CTfix@array\@array \let\CTfix@tabular\@tabular \let\CTfix@tabarray\@tabarray
\let\CTfix@arrayenv\array \let\CTfix@endarray\endarray \let\CTfix@endtabular\endtabular
\let\CTfix@mkpream\@mkpream \let\CTfix@classx\@classx \let\CTfix@insertcolumn\insert@column
\let\CTfix@arraycr\@arraycr \let\CTfix@xarraycr\@xarraycr
\let\CTfix@xargarraycr\@xargarraycr \let\CTfix@yargarraycr\@yargarraycr
\appdef\document@inithook{%
  \let\@array\CTfix@array \let\@@array\@array \let\@tabular\CTfix@tabular
  \let\@tabarray\CTfix@tabarray \let\array\CTfix@arrayenv \let\endarray\CTfix@endarray
  \let\endtabular\CTfix@endtabular \expandafter\let\csname endtabular*\endcsname\endtabular
  \let\@mkpream\CTfix@mkpream \let\@classx\CTfix@classx \let\insert@column\CTfix@insertcolumn
  \let\@arraycr\CTfix@arraycr \let\@xarraycr\CTfix@xarraycr
  \let\@xargarraycr\CTfix@xargarraycr \let\@yargarraycr\CTfix@yargarraycr}
\makeatother

\newcommand{\dislnone}{\cellcolor[HTML]{FFCCC9}\phantom{0/5}}
\newcommand{\dislsome}[1]{\cellcolor[HTML]{FFFC9E}#1}
\newcommand{\dislall}{\cellcolor[HTML]{34FF34}\phantom{5/5}}

\usepackage{graphicx}
\usepackage{orcidlink}

\begin{document}

\title{Surface defect-driven nucleation of dislocations in coherent Ge films on Si(001): A classical molecular dynamics study}

\author{Luis Martín-Encinar \orcidlink{0000-0002-4839-7604}}\affiliation{Dept. of Theoretical, Atomic and Optical Physics, University of Valladolid, 47011, Valladolid, Spain}

\author{Luis A. Marqués \orcidlink{0000-0002-9269-4331}} \affiliation{Dpt. of Electricity and Electronics, E.T.S.I. de Telecomunicación, University of Valladolid, 47011, Valladolid, Spain}

\author{Lourdes Pelaz \orcidlink{0000-0001-7181-1079}}\email[Corresponding author: ]{lourdes.pelaz@uva.es} \affiliation{Dpt. of Electricity and Electronics, E.T.S.I. de Telecomunicación, University of Valladolid, 47011, Valladolid, Spain}\makeatletter

\def\maketitle{
\@author@finish
\title@column\titleblock@produce
\suppressfloats[t]}
\makeatother

\date{\today}

\begin{abstract} 

Classical molecular dynamics simulations were used to investigate the atomic-scale origin of dislocation nucleation in coherently strained Ge films on Si(001), comparing defect-free films with films containing controlled hemispherical surface defects. In defect-free Ge films well above the critical thickness, dislocations nucleated from sufficiently large amorphous regions that spontaneously formed at the surface through thermal agitation. They were predominantly 90$^{\circ}$ misfit dislocations with a random location, propagating mostly perpendicular to the surface dimer rows. In contrast, amorphous, vacancy-rich, or cavity-type surface defects induced the nucleation of dislocations at smaller film thicknesses, always starting at the defective region. The trigger was a strong distortion of the stress field caused by these defects, which produces intense compressive stress at their bottom and promotes an order-to-disorder transition. The resulting amorphous region acted as a transient high-energy state with enhanced atomic mobility, which favored diffusion toward the film surface and recrystallization into a dislocation half-loop that relaxes the film as it evolved. Localized defects allow for control over the nucleation site and, through defect channels, over the propagation direction, offering a route to deterministic defect engineering in strained epitaxial films.

\end{abstract}

\maketitle

\section{Introduction}

Monolithic integration of Ge on Si substrates offers a seamless path to CMOS-compatible Si microelectronics, photonics, high-efficiency photovoltaics and quantum computing devices~\cite{Ryzhak2024,cvitkovich2026,Mallet2026}. However, the 4.2\% lattice mismatch between Ge and Si generates a compressive biaxial strain in the grown film, which relaxes elastically or plastically, depending on the deposition conditions~\cite{SHAH2011,Lee2013,vanacore2015,ARAPKINA2023}. Plastic relaxation occurs through the formation of defects such as misfit dislocations (MDs) --predominantly 60$^{\circ}$ and 90$^{\circ}$ types--, threading dislocations (TDs) and partial dislocations (PDs), such as Frank PDs or Shockley PDs (SPDs). They degrade the structural and electronic quality of the material~\cite{Mallet2026,Tetzner2025,Becker2024} and limit the performance of devices. To minimize the number of dislocations, advanced kinetic, chemical and structural defect engineering strategies have been developed~\cite{Bolkhovityanov2008}: controlled thermal cycles~\cite{VDOVIN2008}, bombardment with ions during epitaxial growth or after growth~\cite{cai2004}, addition of surfactants~\cite{THORNTON1992,Portavoce2004}, or nanopatterning the film~\cite{Gatti2011}. Despite these extensive efforts, a precise understanding of how localized defect zones actively govern dislocation dynamics is still lacking.

Classical theories (for a review, see~\cite{hull1989,FITZGERALD1991}) predict that homogeneous dislocation nucleation requires activation energies that are not accessible during experimental growth conditions. However, in practice, it is assumed that the generation of dislocations is dominated by heterogeneous nucleation, in which surface defects (e.g., impurities, mechanical damage or roughening) act as stress concentrators that lower the effective nucleation barrier below that of homogeneous nucleation~\cite{Eaglesham1989,Jesson1993,tersoff1994}.

Continuum approaches, such as finite element methods, dislocation dynamics, or phase-field models, describe the meso- and macro-scales~\cite{Gatti2011,BIOUD2020,RODNEY2003}, but cannot capture the atomic-scale events that initiate nucleation. Static calculations with atomic resolution have been employed to extract energy barriers for dislocation nucleation, but the proposed paths seem unlikely, as they involve simultaneous and perfectly coordinated rearrangements of many atoms within the Ge film crystal~\cite{maras,Maras2017,Trushin_2016}. Classical molecular dynamics (CMD) has proven to be a fundamental tool for investigating dislocation physics at the atomic scale, offering a natural compromise between atomistic resolution and the ability to simulate systems large enough to accommodate dislocations~\cite{BulatovCai2006,ZepedaRuiz2017,Marzegalli2005APL}. However, most CMD studies have focused on the dynamics of pre-introduced dislocations (e.g., examining their glide, mutual interaction, or interaction with vacancies~\cite{Barbisan2022}) or on the nucleation from specific surface features such as atomic steps~\cite{Godet2009,zhang2018,Godet2004}.

In a previous work, we used CMD simulations of Ge deposition on Si(001) to study the atomic-scale origin of dislocation nucleation in the Ge film~\cite{Luis25}. We found that dislocations preferentially nucleated beneath surface valleys, where strain concentration, low atomic density, and local amorphization promoted stress relaxation and subsequent recrystallization into dislocation half-loops. However, since these effects occurred concurrently and were strongly coupled, the specific contribution of each factor to the dislocation nucleation process could not be clearly identified.

In this work, we design \textit{ad hoc} CMD simulations to isolate and independently assess the role of specific surface defects (local vacancy-rich regions, amorphous-like zones, and surface valleys) in the nucleation of dislocations in strained Ge films on Si(001). First, we consider perfectly coherent (defect-free) Ge films on Si as control simulations, and then we introduce defective regions of different nature and sizes on the Ge film surface.

\section{Simulation details}

To perform our CMD simulations, we used the Large-scale Atomic/Molecular Massively Parallel Simulator (LAMMPS) code~\cite{lammps}. Although machine-learning interatomic potentials have emerged as a promising alternative for describing atomic interactions in CMD simulations, as they offer near-\textit{ab initio} accuracy at a much lower computational cost, their reliability for heterosystems is still under active assessment~\cite{Li2025,Morrow2022}. Consequently, in our study we resorted to the classical Stillinger--Weber (SW) potential~\cite{sw} with the parameterizations of Balamane \textit{et al.}~\cite{balamane} for Si and Posselt \textit{et al.}~\cite{swp} for Ge, and the Gilmer and Grabow mixing rules~\cite{gilmergrabow}, as we found that this combination is suitable for describing surface dynamics~\cite{luis2023} and epitaxial growth~\cite{Luis25} in the Si--Ge system. We also performed some test simulations with the Tersoff potential~\cite{tersoffmc}, which yielded analogous results to SW, indicating that our findings are not an artifact of the interatomic potential.

The simulation cells consisted of a coherent Ge thin film on a Si substrate, with atoms arranged in a perfectly crystalline zinc-blende structure. The size in the $X$ and $Y$ directions was 24$\sqrt{2} a_T^{Si}$ $\times$ 24 $\sqrt{2} a_T^{Si}$, where $a_T^{Si}$ is the equilibrium lattice constant of Si at temperature $T$ and zero pressure ($\approx$18.4 nm $\times$ 18.4 nm). The cell axes $X$, $Y$, and $Z$ were oriented along the [110], [$\Bar{1}$10], and [001] directions, respectively. Periodic boundary conditions (PBCs) were applied in the $X$ and $Y$ directions, with a free surface in the $Z$ direction. The Si substrate consisted of 16 monolayers (MLs), where the lowest four layers were fixed to mimic bulk behavior and prevent rigid-body translation, and the next four layers were used as a thermal bath. On top of the Si substrate, coherent defect-free Ge films of varying thicknesses, ranging from 16 to 40 MLs in 4 ML increments, were constructed to serve as reference samples. Each ML contained 2304 atoms, so the cells ranged from 73728 to 129024 atoms. The Ge atoms of the top layer were arranged along the $Y$ direction to form the typical 2$\times$1 reconstruction of the (001) surface. Since the Ge film is compressed in-plane to the Si lattice parameter, it expands along $Z$, and its interlayer spacing is $\approx$1.48~\AA, compared to $\approx1.36$~\AA\ in the Si substrate. All film thicknesses exceeded the critical threshold identified in previous Ge-on-Si growth simulations (6-11~MLs)~\cite{Luis25}. To investigate the impact of surface defects, we systematically introduced vacancies, amorphous-like structures and cavities onto the surface of the coherent Ge film. These defective regions were modeled as hemispheres for simplicity, requiring only a single parameter, the radius $R$, to define their sizes.

Both coherent and defective samples were annealed for 50 ns at 900 and 1000 K. Except for the fixed Si bottom layers, the atoms in the system evolved freely according to Newton’s equations of motion (NVE ensemble), with an integration timestep of 2 fs. Atoms were initially assigned Maxwell–Boltzmann velocities at the target temperature, and velocity rescaling was carried out every 2000 steps on those belonging to the thermal bath to maintain thermal equilibrium. For statistical purposes, five independent simulation runs were performed for each configuration, varying the random seeds used to generate the defective regions and the initial velocity distributions.

The Open Visualization Tool (OVITO)~\cite{Stukowski_2010} software was used to identify crystallographic structures and dislocations (including Burgers vectors). OVITO classifies atoms by lattice structure on the basis of their first and/or second neighbors. Of particular importance for our study are the so-called \textit{other} atoms, which are characterized by a disordered local environment and are typically associated with lattice defects (point or extended), surfaces, and amorphous regions.

\section{Dislocations in coherent defect-free Ge films on Si}

During the annealing of defect-free, strained Ge-on-Si films, no plastic relaxation was observed at 900 K for any sample. Despite exceeding the critical thickness, the thermal energy was insufficient to overcome the barrier for dislocation nucleation within the 50 ns simulation window. At 1000 K, films with thicknesses below 28 MLs ($\approx$41$\textup{~\AA}$) exhibited the formation of small surface disordered regions, which were fully recrystallized during the run. In contrast, for film thicknesses between 28 and 40 MLs, plastic relaxation occurred in at least one of the five independent simulations for each configuration, resulting in the formation of 90$^{\circ}$ MDs, mostly aligned perpendicular to the surface dimer rows (SDRs). This preferential orientation of dislocations perpendicular to the SDRs may stem from the anisotropic surface stress of the 2$\times$1 reconstruction, which is compressive along the SDRs and tensile along the dimer bonds~\cite{LiuLagally1996}. A similar strain-relief anisotropy is behind the spontaneous formation and alignment of dimer vacancy lines perpendicular to SDRs observed in thin Ge films grown on Si(001)~\cite{Lagally1994}.

\begin{figure*}[htb!]
    \centering
    \includegraphics[width=\textwidth]{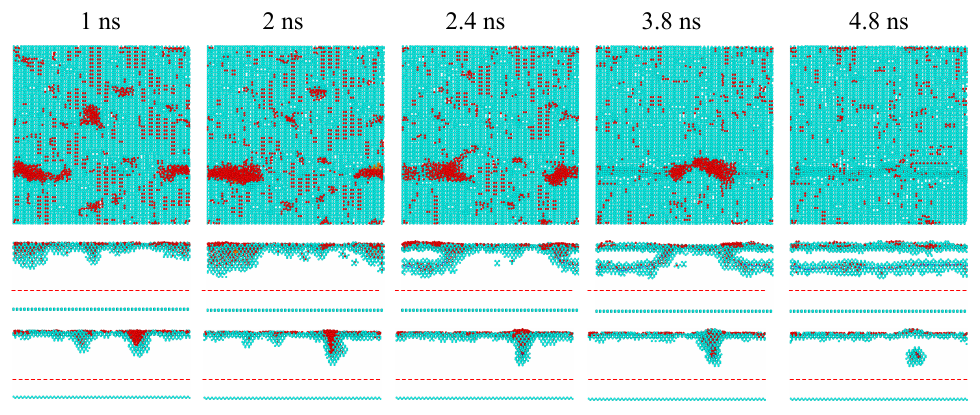}
    \caption{Snapshots taken during annealing at 1000 K of a sample consisting of 32 coherent Ge MLs on Si. Atoms colored according to their local structure: cubic diamond up to \nth{1} or \nth{2} neighbors (\protect\includegraphics[height=1.5ex]{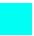}), hexagonal diamond (\protect\includegraphics[height=1.5ex]{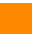}), and \textit{other} (\protect\includegraphics[height=1.5ex]{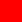}) (perfect cubic diamond atoms are not shown). Upper panels show top views, while middle and bottom panels show $XZ$ and $YZ$ side views, respectively. Dark blue lines indicate dislocations with (a/2) $\langle 011\rangle$ Burgers vector. Horizontal red dashed lines indicate the position of the Ge/Si interface.}
    \label{fig:dislocnucl}
\end{figure*}

Figure~\ref{fig:dislocnucl} illustrates the formation of a 90$^{\circ}$ MD during annealing at 1000 K in a sample with 32 Ge MLs. The nucleation of the dislocation began with the spontaneous formation of a disordered zone on the surface of the Ge film. This disordered region expanded until it recrystallized, expelled some atoms, and formed a dislocation half-loop that propagated along $\langle 011\rangle$ directions. Due to PBCs, its threading arms finally connected, yielding a straight 90$^{\circ}$ MD. They are sessile Lomer dislocations that cannot move by glide. 

In previous simulations of epitaxial growth of Ge on Si at 1000 K~\cite{Luis25}, we observed that dislocations appeared in thinner films of 6 to 11 MLs ($\approx$9 to 16$\textup{~\AA}$ thick), because surface defects that were naturally generated during deposition (low-density regions, disorder and surface roughness) favored their nucleation. In addition, much more complex dislocation networks were observed because dislocation propagation was affected by the roughness of the film surface, as dislocation half-loop threading arms followed surface valleys and avoided islands. Here, in \textit{ad hoc} coherent Ge films on Si simulations, the nucleation sites were random because surface valleys and defects were initially absent. Without roughness to guide them, the threading arms propagated mainly along $\langle 011 \rangle$ directions, where the 90$^{\circ}$ MDs core naturally lies.

\begin{figure}[htb!]
    \centering
    \includegraphics[width=\columnwidth]{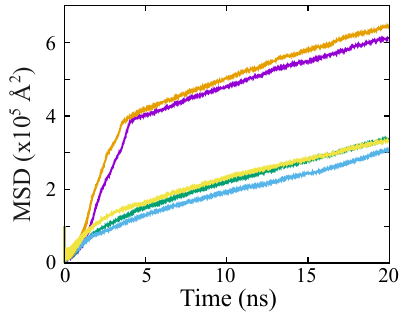}
    \caption{Comparison of the total MSD at 1000 K for the five annealing simulations of samples with 32 coherent Ge MLs on Si. Orange and purple curves correspond to simulations where dislocations formed.}
    \label{fig:msd}
\end{figure}

Figure~\ref{fig:msd} compares the evolution of the total Mean Squared Displacement (MSD) during the initial 20 ns for the five annealing simulations of samples with 32 coherent Ge MLs on Si at 1000 K. In three simulations, MSD values remained low, and no dislocations formed; only surface atoms exhibited significant atomic displacements (the contribution to the MSD of four-fold coordinated bulk atoms is negligible). In the other two simulations, where 90$^{\circ}$ MDs appeared, MSD increased abruptly, evidencing significant atomic rearrangements; once the dislocations were completely formed, MSD recovered the slope characteristic of surface diffusion. The abrupt increase in MSD is therefore associated with dislocation nucleation and propagation.

\begin{figure*}[htb!]
    \centering
    \includegraphics[width=\textwidth]{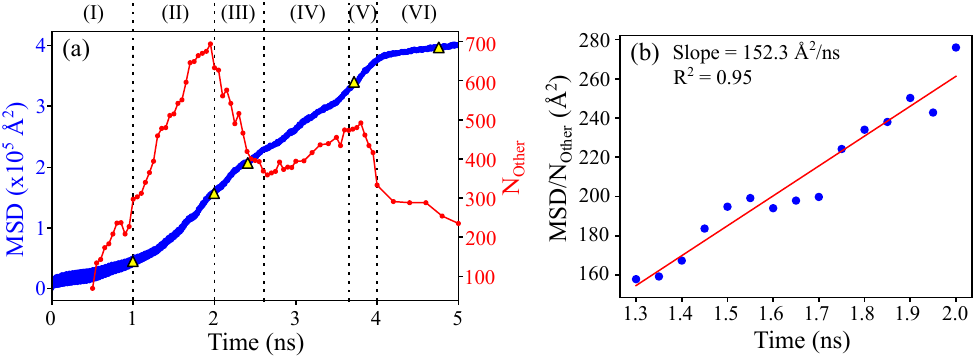}
    \caption{(a) Evolution of the total MSD (blue line) and the number of \textit{other} atoms $N_{Other}$ (red line) for the sample of Fig.~\ref{fig:dislocnucl}. Yellow triangles indicate the times of the snapshots in Fig.~\ref{fig:dislocnucl}. (b) Total MSD divided by $N_{Other}$ (blue circles) on the time interval where the disordered region grows. The red line is a linear fit.}
    \label{fig:mobility}
\end{figure*}

 The sample whose evolution was displayed in Fig.~\ref{fig:dislocnucl} corresponds to the purple curve in Fig.~\ref{fig:msd}. Focusing on the times where this curve shows the highest slope, in Fig.~\ref{fig:mobility}(a) we plot the total MSD together with the number of \textit{other} atoms $N_{Other}$ in the Ge film (excluding surface atoms). We distinguish six different zones: (I) during the first ns: the MSD slope corresponds to surface diffusion; (II) from 1 to 2 ns: the MSD slope and $N_{Other}$ increase, the latter reaching its maximum at 2 ns when the disordered region is fully formed; (III) from 2 to 2.6 ns: the MSD slope is equal to that of the previous zone while $N_{Other}$ gradually decreases as the disordered region partially recrystallizes into a dislocation half-loop; (IV) from 2.6 to 3.7 ns: the MSD slope is slightly smaller than that of the previous zones, and $N_{Other}$ increases, corresponding to the propagation of the dislocation half-loop; (V) from 3.7 to 4 ns: a slight increase in the MSD slope and a sharp drop in $N_{Other}$ are associated with atomic rearrangement during the annihilation of the dislocation half-loop threading arms through PBCs; and (VI) beyond 4 ns: the 90$^{\circ}$ MD is complete, the MSD slope recovers the characteristic surface diffusion value, while $N_{Other}$ decreases further due to residual atomic rearrangements in the dislocation core.

Taking into account that during the fast increase in total MSD the main contribution arises from the displacement of \textit{other} atoms, we estimated their mobility by dividing the total MSD by $N_{Other}$ at times between 1.3 and 2 ns (when the disordered region was largest and there was a significant number of diffusing atoms). The calculated data points, along with a linear fit, are represented in Fig.~\ref{fig:mobility}(b). The slope of the fit line gives a mobility value of 0.15 $\textup{~\AA}^2$/ps, which is in agreement with the value obtained for bulk amorphous Ge ($a$-Ge) at 1000 K (see Fig.~\ref{fig:appC}(a) in the Appendix). This finding, together with the radial distribution function g(r) of the disordered region (shown in Fig.~\ref{fig:appC}(b) in the Appendix) corroborates the amorphous nature of these disordered regions. This also demonstrates that local amorphization favors nucleation of dislocations in strained Ge films, even in the absence of surface roughness or pre-existing 60$^{\circ}$ MDs, as it is generally assumed~\cite{BOLKHOVITYANOV2013,BOLKHOVITYANOV2010}.

\begin{figure}[htb!]
    \centering
    \includegraphics[width=\columnwidth]{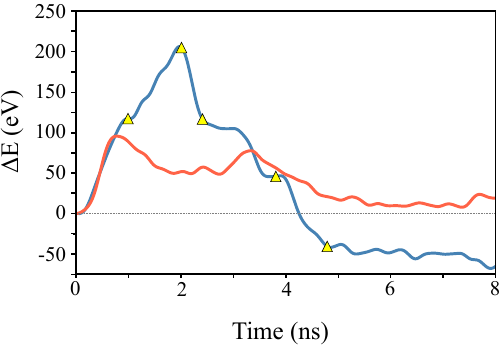}
    \caption{Evolution of the potential energy variation $\Delta E$ with respect to the initial coherent state for two samples consisting of 32 coherent Ge MLs on Si at 1000 K. The blue curve corresponds to a simulation in which a 90$^{\circ}$ MD nucleates and propagates (Fig.~\ref{fig:dislocnucl}), whereas the orange curve corresponds to a simulation where only surface diffusion occurs. Yellow triangles indicate the times of snapshots in Fig.~\ref{fig:dislocnucl}. }
    \label{fig:evolenergy}
\end{figure}

Figure~\ref{fig:evolenergy} compares the evolution of the potential energy variation $\Delta E$ (relative to the initial coherent state) at 1000 K for the 32 Ge MLs sample shown in Fig.~\ref{fig:dislocnucl} and for another 32 Ge MLs sample in which no dislocations were formed (i.e., only surface diffusion occurred, yellow curve in Fig.~\ref{fig:msd}). In both cases, $\Delta E$ initially increases due to the thermal energy supplied to the samples to reach the target annealing temperature. In the sample where no dislocation was formed, thermal agitation leads to surface disorder with no film relaxation, and $\Delta E$ is always above 0. Initially, some small and transient disordered regions were generated at the surface (bumps in the $\Delta E$ curve), but atoms eventually rearranged. In the sample where a 90$^{\circ}$ MD formed, $\Delta E$ increases significantly, reaching a maximum at approximately 2 ns, and then decreases to about 50 eV below the coherent reference. The increase in energy coincides with the growth of the disordered region identified in Figs.~\ref{fig:dislocnucl} and \ref{fig:mobility}(a), while the subsequent decrease in energy occurred as the disordered region partially recrystallized into a dislocation half-loop and propagated through the film. Once the 90$^{\circ}$ MD is fully formed, $\Delta E$ becomes negative, indicating that the relaxed configuration containing a 90$^{\circ}$ MD is energetically more favorable than the strained perfectly coherent film.

\section{Dislocations in coherent defective Ge films on Si}

In previous CMD simulations of Ge deposition on Si~\cite{Luis25}, we observed that dislocations nucleated in surface valley regions of amorphous nature, with local atomic densities 5 to 15\% lower than crystalline Ge, and with depths ranging from 10 to 20$\textup{~\AA}$. To disentangle the effects of amorphization, low-density zones and surface valleys in the formation of dislocations, in this study we introduced \textit{ad hoc} defective regions of hemispherical shape in samples with 20 coherent Ge MLs on Si. This film thickness is above the critical thickness found in deposition simulations (6-11~MLs)~\cite{Luis25}, yet below that observed in previous coherent samples (no dislocations were found for Ge films of $\le$24 MLs in any of the simulations performed at 900 or 1000 K). We considered hemispheres on the surface of the Ge film with radii of 9, 11, 14, 18 and 22 $\textup{~\AA}$ (to encompass the range of sizes observed in deposition simulations). Defective regions were created inside these hemispheres to analyze the role of:

\begin{itemize}
\item
Amorphization, by randomly displacing atoms between 0 and 3$\textup{~\AA}$ in all three spatial directions (5\% of the atoms were also randomly removed to mimic the density of $a$-Ge)~\cite{NoteAmorph}.
\item
Low-density regions, by randomly removing Ge atoms to achieve local vacancy densities $\rho_{vac}$ of 5, 10, 20 and 40\%~\cite{NoteVac}. 
\item
Surface valleys, by introducing cavities in which all Ge atoms are removed.

\end{itemize}

Once these defective zones were created, samples were relaxed using the conjugate gradient method to avoid atoms being artificially too close or too far apart after their random displacements and/or removal. The relaxed configurations were then annealed at 900 and 1000 K for 50 ns (as in the coherent Ge film simulations). For statistical purposes, five independent CMD runs were performed at each temperature by changing the random seeds used to generate: (1) the initial Maxwell–Boltzmann velocity distribution of atoms; (2) the atomic displacements to create the amorphous hemispheres; and (3) the set of atoms removed in the vacancy and amorphous hemispheres. 

Table~\ref{tab:summary1000} summarizes the simulation results for T $=$ 1000 K. For small defect radii, no dislocations formed. As the radius of the defective region increased, dislocations were more likely to nucleate. Comparing the results corresponding to the amorphous hemispheres with those of the crystalline hemispheres with $\rho_{vac}$=5\% (the natural amorphous density), we found that dislocations nucleated at smaller $R$ if the defective region was initially amorphized. To obtain a similar effectiveness in dislocation formation with vacancy hemispheres, we had to reach a vacancy concentration of 20\%. In turn, when the vacancy concentration is even higher or a cavity is introduced, dislocation formation becomes more likely than in the amorphous case. The results for T $=$ 900 K (see Table~\ref{tab:summary900}) indicate that the critical defect sizes at which dislocations started to form were larger. As expected in a thermally-activated process, the dynamics is slower at lower temperature, and only in the most favorable conditions dislocations formed during the simulation time of 50 ns.

\begin{table*}[t!]
\centering
\captionsetup{position=top}
\caption{Summary of the results after the annealing at (a) 1000~K and (b) 900~K of samples consisting of 20 coherent Ge MLs on Si with hemispherical amorphous zones, vacancy-rich regions, and cavities of different radii. Cells are colored according to the most frequent event observed in the five simulation runs: green means that dislocations were formed in all cases, red in none of them, and yellow that dislocations were formed only in some cases, indicating its corresponding fraction.}
\label{tab:summary}
\setlength{\tabcolsep}{8pt} 
\setlength{\lineskip}{8pt}
\subfloat[1000 K\label{tab:summary1000}]{%
\begin{tabular}{|c|c|c|c|c|c|}
\hline
\diagbox{Type}{R ($\textup{\AA}$)} & 9 & 11 & 14 & 18 & 22 \\ \hline
Amorphous         & \dislnone & \dislnone      & \dislsome{2/5} & \dislall       & \dislall       \\ \thickhline
$\rho_{vac}=5\%$  & \dislnone & \dislnone      & \dislnone      & \dislnone      & \dislsome{3/5} \\ \hline
$\rho_{vac}=10\%$ & \dislnone & \dislnone      & \dislnone      & \dislsome{3/5} & \dislall       \\ \hline
$\rho_{vac}=20\%$ & \dislnone & \dislnone      & \dislsome{3/5} & \dislall       & \dislall       \\ \hline
$\rho_{vac}=40\%$ & \dislnone & \dislsome{3/5} & \dislall       & \dislall       & \dislall       \\ \thickhline
Cavities          & \dislnone & \dislsome{1/5} & \dislall       & \dislall       & \dislall       \\ \hline
\end{tabular}}
\hfill
\subfloat[900 K\label{tab:summary900}]{%
\begin{tabular}{|c|c|c|c|c|c|}
\hline
\diagbox{Type}{R ($\textup{\AA}$)} & 9 & 11 & 14 & 18 & 22 \\ \hline
Amorphous         & \dislnone & \dislnone      & \dislnone      & \dislsome{1/5} & \dislsome{2/5} \\ \thickhline
$\rho_{vac}=5\%$  & \dislnone & \dislnone      & \dislnone      & \dislnone      & \dislnone      \\ \hline
$\rho_{vac}=10\%$ & \dislnone & \dislnone      & \dislnone      & \dislnone      & \dislnone      \\ \hline
$\rho_{vac}=20\%$ & \dislnone & \dislnone      & \dislnone      & \dislnone      & \dislsome{3/5} \\ \hline
$\rho_{vac}=40\%$ & \dislnone & \dislnone      & \dislnone      & \dislsome{3/5} & \dislall       \\ \thickhline
Cavities          & \dislnone & \dislsome{1/5} & \dislsome{3/5} & \dislsome{1/5} & \dislsome{1/5} \\ \hline
\end{tabular}}
\end{table*}

In all simulations with dislocations, their nucleation originated in the defective region on the Ge film. Their evolution followed the same sequence described in the coherent defect-free samples: nucleation and/or growth of amorphous regions, recrystallization into dislocation half-loops and subsequent propagation along the film. At 1000 K, the dislocations that nucleated from local vacancy-rich and amorphous-like regions were preferentially 90$^{\circ}$ MDs perpendicular to SDRs (as it was the case of coherent defect-free Ge films on Si simulations). However, for the largest defects and the highest vacancy concentrations, other types of dislocations were also formed: (i) small dislocation networks; (ii) PDs, characterized by the presence of stacking faults (SFs) that adopted a hexagonal diamond structure; and (iii) 90$^{\circ}$ MDs associated with the generation of SPDs. Illustrative examples of dislocation nucleation at 1000 K from an amorphous domain, vacancy-rich region, and cavity are provided in Sections S1-S3 of the Supplementary Material. At 900 K, nucleation was restricted to the largest defects, and most runs remained at intermediate stages after 50 ns, showing disordered regions or dislocation half-loops accompanied by SFs in formation. 

The formation of dislocations from disordered zones is associated with the larger configurational freedom and atomic mobility within the amorphous phase, which facilitate the cooperative atomic rearrangements required for dislocation nucleation. Nevertheless, the presence of amorphous hemispherical regions in the Ge film did not always lead to the nucleation of dislocations because there are two competing effects: (i) recrystallization into a perfectly stressed film and (ii) growth of the amorphous region up to sizes that favor the subsequent transformation into a dislocation half-loop. Small amorphous zones were more prone to recrystallize than to evolve into dislocations. 

In hemispherical regions with low vacancy concentrations, vacancies were free to diffuse and annihilate at the surface. In contrast, at high vacancy concentrations ($\rho_{vac}$ $\geq$ 20\%), the defective region became amorphous. If its size was not large enough, the damage was cured, restoring the crystalline order, but if it was above a critical size, it turned into dislocation half-loops that evolved into MDs.

In the case of cavities, nucleation started at their bottom, through the formation of an amorphous region that extended downward to the Ge/Si interface and then propagated along the sidewalls of the cavity toward the film surface. In most simulations, dislocation half-loops and 90$^{\circ}$ MDs with threading arms were observed, but their propagation was not complete within the simulation time of 50 ns.

\begin{figure*}[htb!]
    \centering
    \includegraphics[width=\textwidth]{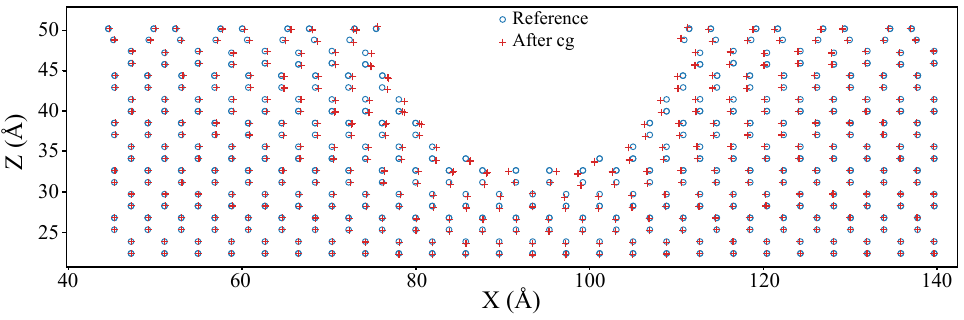}
    \caption{Atomic displacements induced by the relaxation of a surface cavity ($R=18$~\AA) in a coherent 20 ML Ge film on Si. The $XZ$-plane projection shows atoms within a $5~\mbox{\AA}$-thick slice ($92.5 \le Y \le 97.5$~\AA) centered on the cavity. Blue circles and red crosses represent atomic positions in the initial configuration (cavity creation) and after conjugate gradient (cg) relaxation, respectively.}
    \label{fig:desp_hollow18}
\end{figure*}

A key aspect in dislocation nucleation is the stress field distortion introduced by the defective hemispherical regions in the coherent Ge film. In the upper part of the hemispheres, atoms can move toward the defective core, as illustrated in Fig.~\ref{fig:desp_hollow18}, driven by high vacancy concentrations, cavities, or the high atomic mobility of the amorphous phase (it can expand toward the free surface under biaxial compression), leading to relaxation of atomic strain. At the bottom of the hemispheres, atoms are dragged inward by the upper layers. Because the underlying atomic layer is already complete, this inward pull generates a strong localized compressive strain around the center.

\begin{figure*}[htb!]
    \centering
    \includegraphics[width=\textwidth]{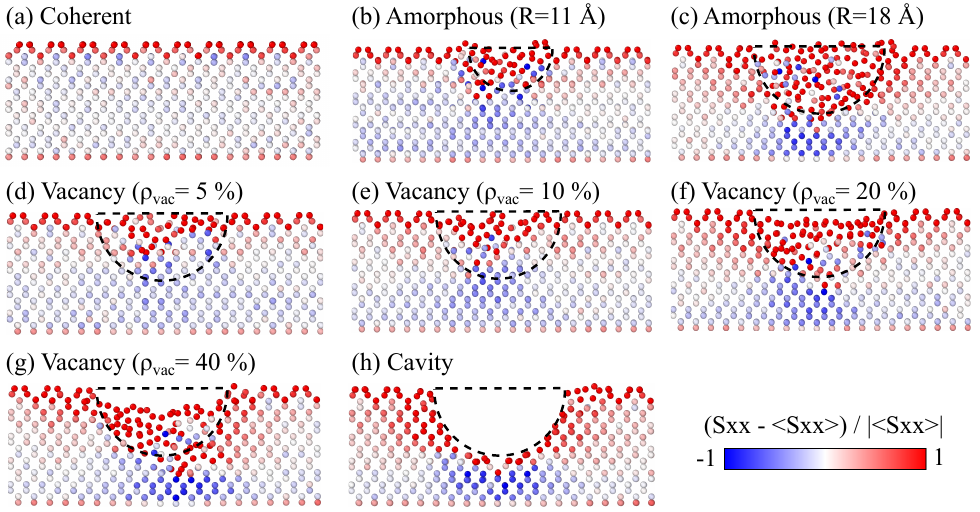}
    \caption{Atomic stress maps on a $5$~\AA-thick $XZ$ slice centered on the defective region, for a coherent 20-ML Ge film on Si. (a) coherent (defect-free) film, (b-c) amorphous hemispheres of $R$ = 11 and 18~\AA, (d-g) vacancy-rich hemispheres with $\rho_{vac}=$5, 10, 20 and 40\% for $R$=18~\AA, and (h) a cavity of $R$=18~\AA. Atoms are colored according to $(S_{xx}-\langle S_{xx}\rangle)/|\langle S_{xx}\rangle|$, where $S_{xx}$ is the atomic stress along $X$ and $\langle S_{xx}\rangle$ its average in the defect-free film. Blue indicates stronger compression than average and red relaxed regions. Black dashed lines show the initial defective hemispheres.}
    \label{fig:stress}
\end{figure*}

In Fig.~\ref{fig:stress} we show the resulting stress fields in a coherent defect-free sample of Ge on Si and in some representative defective cases. The atomic stress tensor was calculated after the conjugate gradient relaxation of the samples, using the per-atom virial stress implemented in LAMMPS (compute stress/atom)~\cite{Thompson2009} divided by the \textit{Voronoi volume} of each atom. For surface atoms, we assumed for simplicity that the Voronoi volume is that of an atom in a perfect diamond lattice site.

Compressive stress concentrates near the base of these hemispheres (blue), while the lateral regions become more relaxed than the coherent stressed Ge film (red). Larger hemisphere radii enhance the stress distortion, intensifying the compressive field at the bottom. The stress distortion also scales with vacancy concentration. For low vacancy concentrations (5 and 10\%), the defective zones remain crystalline and lack strong localized stress concentrations. For higher concentrations (20 and 40\%), the region becomes amorphous and a much more pronounced distortion of the stress field is observed.

Dislocation formation is most effective in cases with more extended and intensely compressed areas. For instance, while the mean compressive biaxial stress in a coherent defect-free sample is $\approx$4 GPa, the stress at the bottom of defective hemispheres can escalate to $\approx$8–9 GPa. This localized compressive stress promotes an order-to-disorder transition~\cite{Kelsall2021}, favoring both nucleation (at the bottom in the case of cavities) and/or growth of amorphous zones (at the bottom and within the hemisphere in the case of amorphous and high vacancy concentrations). This amorphization, in turn, facilitates the atomic relaxation of upper layers, which further concentrates the compressive stress at the bottom. Once the amorphous zone reaches a critical size, the lattice reorganizes by omitting an atomic plane, thereby nucleating a dislocation half-loop that subsequently propagates through the film.

We also tested flat (without initial strain-field distortion) amorphous regions of different depths in Ge films on Si, always keeping a total number of atoms equivalent to 20 Ge MLs. Some layers initially exhibited planar regrowth but stacking defects appeared in random positions along the regrowth front. These defects locally delayed recrystallization, producing a stress field distortion that, in turn, promoted the nucleation of a dislocation half-loop. 

We have shown that the introduction of defective hemispheres into the strained Ge film determines the exact nucleation site of the dislocation on the film surface. This contrasts with perfectly coherent Ge films on Si and previous deposition simulations~\cite{Luis25}, where dislocations emerged at random positions along the film surface. In most cases, the final 90\({}^{\circ }\) MD formed perpendicular to SDRs. To investigate whether both the nucleation point and the propagation direction of dislocations can be controlled, we introduced semi-cylindrical amorphous channels into the 20 ML coherent Ge film on Si, aligned parallel to the SDRs, where dislocations naturally develop less frequently. They were generated using the same procedure and radii as for the amorphous hemispheres. We performed five annealing simulations for each sample at 900 and 1000 K for 50 ns.

\begin{figure*}[htb!]
   \centering
   \includegraphics[width=\textwidth]{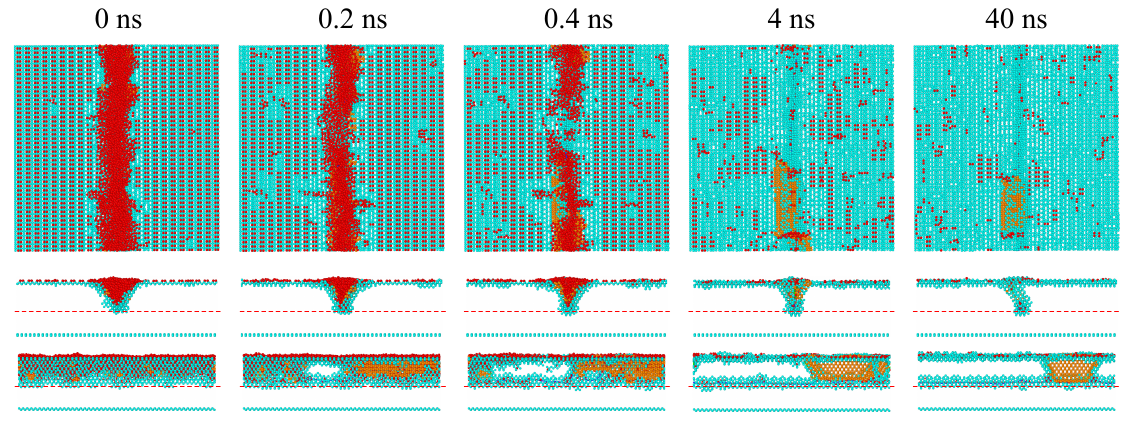}
   \caption{Snapshots taken during the annealing at 1000 K of a sample consisting of 20 Ge MLs coherently grown on Si, where we introduced an amorphous channel of radius 18$\textup{~\AA}$ centered on the surface. Atoms are colored according to their local structure: cubic diamond up to \nth{1} or \nth{2} neighbors (\protect\includegraphics[height=1.5ex]{./lightblue.png}), hexagonal diamond (\protect\includegraphics[height=1.5ex]{./orange.png}), and \textit{other} (\protect\includegraphics[height=1.5ex]{./red.png}) (perfect cubic diamond atoms are not shown). Upper panels show top views, while middle and bottom panels show $XZ$ and $YZ$ side views, respectively. Dark blue lines indicate dislocations with (a/2) $\langle 011\rangle$ Burgers vector. Horizontal red dashed lines indicate the position of the Ge/Si interface.}
   \label{fig:canal_amorfo}
\end{figure*}

 At 1000 K, dislocations formed for all channel radii, while at 900 K they formed for radii $R \geq 11$~\AA. Thinner channels mostly produced straight 90\({}^{\circ }\) MDs, whereas in thicker channels MDs were increasingly accompanied by SFs in the form of hexagonal Ge. An illustrative example of this dislocation nucleation mechanism within the defective amorphous channels is provided in Fig.~\ref{fig:canal_amorfo}.  While recrystallization in hemispheres proceeds simultaneously from all directions, it cannot advance along the longitudinal extension of the channels. Small dislocation half-loops generated along the amorphous channels and subsequently merged during propagation. Dislocations formed more easily (for smaller radii) than in amorphous hemispheres, and consistently aligned with the initial channel direction.

\section{Conclusions}

We employed classical molecular dynamics simulations with the Stillinger--Weber potential to investigate the atomic-scale origin of dislocation nucleation in coherent Ge films on Si(001). Our study compares defect-free films, which serve as references, with films containing controlled hemispherical surface defects.

In coherent defect-free Ge films, dislocations nucleate homogeneously from sufficiently large amorphous regions that spontaneously form on the surface due to thermal agitation, and only at Ge thicknesses significantly larger than those found in simulations of the complete deposition process~\cite{Luis25}. Dislocations are predominantly 90$^{\circ}$ misfit dislocations, with a random origin and a propagation direction mostly perpendicular to the surface dimer rows. 

Hemispherical surface defects (amorphous, vacancy-rich, or cavities) induce heterogeneous nucleation, always starting at the defective region and at smaller Ge thicknesses. The dislocations are also predominantly 90$^{\circ}$ misfit dislocations that propagate mostly perpendicular to surface dimer rows. Other dislocation types were observed, such as small dislocation networks and partial dislocations. The trigger for nucleation is a strong distortion of the stress field, which produces intense compressive stress at the bottom of the defect when the atoms that surround it can relax toward its interior. 

The localized high compressive stress promotes an order-to-disorder transition. The high atomic mobility within the amorphous region favors the diffusion of atoms toward the film surface, allowing the formation of the dislocation half-loop. The amorphous phase acts as a transient high-energy state —analogous to a saddle point— that facilitates subsequent plastic relaxation. The mechanism observed in our simulations contrasts with the one proposed from static calculations that involves direct nucleation of the half-loop within the crystal lattice through a coordinated and simultaneous motion of many atoms~\cite{maras,Maras2017}, without including thermal or entropic contributions.

The main results were obtained at 1000 K, and analogous behavior was verified at 900 K. As expected for a thermally activated process, the dynamics are slower at lower temperatures, so larger defects that enhance the distortion of the strain field are required for dislocation nucleation to occur within the simulated time.

Localized defects allow the dislocation nucleation site to be controlled, and defect channels additionally control the propagation direction. Intentionally introduced localized defects are thus a promising tool for deterministic defect engineering in strained epitaxial films.

\section*{Acknowledgments}
This work has been supported by the Spanish Ministerio de Ciencia e Innovación under Project No. PID2024-158379NB-I00.

\begin{appendix}
\setcounter{figure}{0}
\renewcommand{\thefigure}{\thesection\arabic{figure}}
\renewcommand{\theHfigure}{app.\thefigure} 

\section{Amorphous-liquid phase transition in Ge}\label{appendixA}

We calculated the radial distribution function $g(r)$ and the atomic mobility in disordered Ge samples at different temperatures, using the SW potential with the Ge parametrization of Posselt \textit{et al.}~\cite{swp}. Our simulations were performed with cells consisting of 7840 Ge atoms initially arranged in a diamond lattice of size 10 $a_T^{Ge}$ $\times$ 7 $\sqrt{2}$ $a_T^{Ge}$ $\times$ 7 $\sqrt{2}$ $a_T^{Ge}$, where $a_T^{Ge}$ is the equilibrium lattice constant of Ge at temperature T and zero applied pressure. $X$, $Y$ and $Z$ cell axes were oriented along [100], [011] and [0$\Bar{1}$1] directions, respectively. PBCs were applied in all spatial directions. We generated the disordered Ge samples by a melting-quenching process. First, the initial crystalline Ge samples were heated to 3000 K and then quenched to the desired temperature by using a Berendsen thermostat with a slow cooling rate of 0.2 K/ps. Finally, the quenched samples were equilibrated at constant temperature to calculate the $g(r)$ and the atomic mobility. Based on the $g(r)$ functions, the amorphous to liquid transition takes place at a temperature between 1200 K and 1300 K. However, the change in the slope of the atomic mobility occurs around 1100 K.

\begin{figure*}[htbp!]
    \centering
    \includegraphics[width=\textwidth]{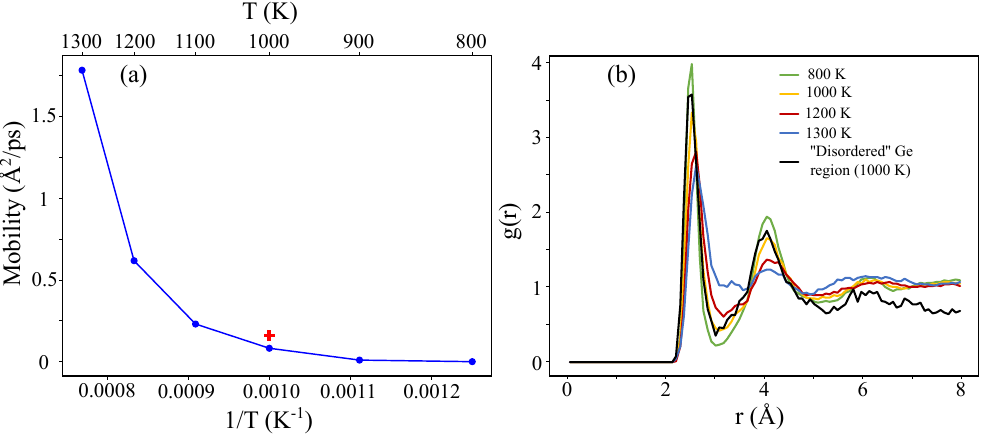}
    \caption{(a) Atomic mobility in disordered Ge samples equilibrated at different temperatures. The red cross is the atomic mobility of the disordered region obtained from Fig.~\ref{fig:mobility}. (b) Radial distribution function $g(r)$.}
    \label{fig:appC}
\end{figure*}

\end{appendix}


\bibliography{references_paper.bib} 

@article{Ryzhak2024,
  author  = {Ryzhak, Diana and Aberl, Johannes and Prado-Navarrete, Enrique and Vuku{\v{s}}i{\'c}, Lada and Corley-Wiciak, Agnieszka Anna and Skibitzki, Oliver and Zoellner, Marvin Hartwig and Schubert, Markus Andreas and Virgilio, Michele and Brehm, Moritz and Capellini, Giovanni and Spirito, Davide},
  title   = {Nanoheteroepitaxy of {Ge} and {SiGe} on {Si}: role of composition and capping on quantum dot photoluminescence},
  journal = {Nanotechnology},
  volume  = {35},
  number  = {50},
  pages   = {505001},
  year    = {2024},
  doi     = {10.1088/1361-6528/ad7f5f}
}

@misc{cvitkovich2026,
  author  = {Cvitkovich, Lukas and Stano, Peter and Bougeard, Dominique and Niquet, Yann-Michel and Loss, Daniel},
  title   = {Increasing valley splitting in {Si/SiGe} by practically achievable heterostructure profiles},
  year    = {2026},
  note    = {arXiv:2603.19769}
}

@article{Mallet2026,
  author  = {Mallet, Anne-Flore and Gourhant, Olivier and Arette-Hourquet, Adam and Aouassa, Mansour and Duluard, Christophe and Duru, Romain and Favre, Luc and Berbezier, Isabelle},
  title   = {Advanced process for the fabrication of defect-free {Ge}-rich {SiGe} on insulator layers},
  journal = {Materials Science in Semiconductor Processing},
  volume  = {207},
  pages   = {110442},
  year    = {2026},
  doi     = {10.1016/j.mssp.2026.110442}
}

@article{SHAH2011,
  author  = {Shah, V. A. and Dobbie, A. and Myronov, M. and Leadley, D. R.},
  title   = {High quality relaxed {Ge} layers grown directly on a {Si}(001) substrate},
  journal = {Solid-State Electronics},
  volume  = {62},
  number  = {1},
  pages   = {189--194},
  year    = {2011},
  doi     = {10.1016/j.sse.2011.03.005}
}

@article{Lee2013,
  author  = {Lee, Kwang Hong and Jandl, Adam and Tan, Yew Heng and Fitzgerald, Eugene A. and Tan, Chuan Seng},
  title   = {Growth and characterization of germanium epitaxial film on silicon (001) with germane precursor in metal organic chemical vapour deposition ({MOCVD}) chamber},
  journal = {AIP Advances},
  volume  = {3},
  number  = {9},
  pages   = {092123},
  year    = {2013},
  doi     = {10.1063/1.4822424}
}

@article{vanacore2015,
  author  = {Vanacore, G. M. and Nicotra, G. and Zani, M. and Bollani, M. and Bonera, E. and Montalenti, F. and Capellini, G. and Isella, G. and Osmond, J. and Picco, A. and Boioli, F. and Tagliaferri, A.},
  title   = {Delayed plastic relaxation limit in {SiGe} islands grown by {Ge} diffusion from a local source},
  journal = {Journal of Applied Physics},
  volume  = {117},
  number  = {10},
  pages   = {104309},
  year    = {2015},
  doi     = {10.1063/1.4914409}
}

@article{ARAPKINA2023,
  author  = {Arapkina, Larisa V. and Chizh, Kirill V. and Dubkov, Vladimir P. and Storozhevykh, Mikhail S. and Yuryev, Vladimir A.},
  title   = {Evolution of {Ge} wetting layers growing on smooth and rough {Si}(001) surfaces: {I}solated $\{105\}$ facets as a kinetic factor of stress relaxation},
  journal = {Applied Surface Science},
  volume  = {608},
  pages   = {155094},
  year    = {2023},
  doi     = {10.1016/j.apsusc.2022.155094}
}

@article{Tetzner2025,
  author  = {Tetzner, H. and Corley-Wiciak, A. A. and Devaiya, A. J. and Concepci{\'o}n, O. and Stolarek, D. and Schubert, M. A. and Yamamoto, Y. and Buca, D. and Capellini, G.},
  title   = {Dislocations influence the background hole densities in {Ge/Si} virtual substrates},
  journal = {Applied Physics Letters},
  volume  = {127},
  number  = {25},
  pages   = {251901},
  year    = {2025},
  doi     = {10.1063/5.0308836}
}

@article{Becker2024,
  author  = {Becker, L. and Storck, P. and Liu, Y. and Schwalb, G. and Schroeder, T. and Fischer, I. A. and Albrecht, M.},
  title   = {Optimizing misfit dislocation glide kinetics for enhanced threading dislocation density reduction in {Si}$_{1-x}${Ge}$_{x}$/{Si}(001) layers through dynamic growth rate control},
  journal = {Journal of Applied Physics},
  volume  = {135},
  number  = {20},
  pages   = {205303},
  year    = {2024},
  doi     = {10.1063/5.0204318}
}

@article{hull1989,
  author  = {Hull, R. and Bean, J. C.},
  title   = {Nucleation of misfit dislocations in strained-layer epitaxy in the {Ge}$_{x}${Si}$_{1-x}$/{Si} system},
  journal = {Journal of Vacuum Science \& Technology A},
  volume  = {7},
  number  = {4},
  pages   = {2580--2585},
  year    = {1989},
  doi     = {10.1116/1.575800}
}

@article{FITZGERALD1991,
  author  = {Fitzgerald, E. A.},
  title   = {Dislocations in strained-layer epitaxy: theory, experiment, and applications},
  journal = {Materials Science Reports},
  volume  = {7},
  number  = {3},
  pages   = {87--142},
  year    = {1991},
  doi     = {10.1016/0920-2307(91)90006-9}
}

@article{Eaglesham1989,
  author  = {Eaglesham, D. J. and Kvam, E. P. and Maher, D. M. and Humphreys, C. J. and Bean, J. C.},
  title   = {Dislocation nucleation near the critical thickness in {GeSi/Si} strained layers},
  journal = {Philosophical Magazine A},
  volume  = {59},
  number  = {5},
  pages   = {1059--1073},
  year    = {1989},
  doi     = {10.1080/01418618908209837}
}

@article{Jesson1993,
  author  = {Jesson, D. E. and Pennycook, S. J. and Baribeau, J.-M. and Houghton, D. C.},
  title   = {Direct imaging of surface cusp evolution during strained-layer epitaxy and implications for strain relaxation},
  journal = {Physical Review Letters},
  volume  = {71},
  number  = {11},
  pages   = {1744--1747},
  year    = {1993},
  doi     = {10.1103/PhysRevLett.71.1744}
}

@article{tersoff1994,
  author  = {Tersoff, J. and LeGoues, F. K.},
  title   = {Competing relaxation mechanisms in strained layers},
  journal = {Physical Review Letters},
  volume  = {72},
  pages   = {3570--3573},
  year    = {1994},
  doi     = {10.1103/PhysRevLett.72.3570}
}

@article{Bolkhovityanov2008,
  author  = {Bolkhovityanov, Yu. B. and Gutakovskii, A. K. and Deryabin, A. S. and Pchelyakov, O. P. and Sokolov, L. V.},
  title   = {Potentialities and basic principles of controlling the plastic relaxation of {GeSi/Si} and {Ge/Si} films with stepwise variation in the composition},
  journal = {Semiconductors},
  volume  = {42},
  number  = {1},
  pages   = {1--20},
  year    = {2008},
  doi     = {10.1134/S1063782608010016}
}

@article{VDOVIN2008,
  author  = {Vdovin, V. I. and Zakharov, N. D.},
  title   = {Misfit dislocation generation in {SiGe} epitaxial layers supersaturated with intrinsic point defects},
  journal = {Thin Solid Films},
  volume  = {517},
  number  = {1},
  pages   = {278--280},
  year    = {2008},
  doi     = {10.1016/j.tsf.2008.08.022}
}

@article{cai2004,
  author  = {Cai, J. and Mooney, P. M. and Christiansen, S. H. and Chen, H. and Chu, J. O. and Ott, J. A.},
  title   = {Strain relaxation and threading dislocation density in helium-implanted and annealed {Si}$_{1-x}${Ge}$_{x}$/{Si}(100) heterostructures},
  journal = {Journal of Applied Physics},
  volume  = {95},
  number  = {10},
  pages   = {5347--5351},
  year    = {2004},
  doi     = {10.1063/1.1699488}
}

@article{THORNTON1992,
  author  = {Thornton, J. M. C. and Williams, A. A. and Macdonald, J. E. and {van Silfhout}, R. G. and Finney, M. S. and Norris, C.},
  title   = {Strain relaxation during the surfactant modified epitaxial growth of {Ge/Si}(001)},
  journal = {Surface Science},
  volume  = {273},
  number  = {1},
  pages   = {1--8},
  year    = {1992},
  doi     = {10.1016/0039-6028(92)90270-G}
}

@article{Portavoce2004,
  author  = {Portavoce, A. and Berbezier, I. and Ronda, A.},
  title   = {{Sb}-surfactant-mediated growth of {Si} and {Ge} nanostructures},
  journal = {Physical Review B},
  volume  = {69},
  number  = {15},
  pages   = {155416},
  year    = {2004},
  doi     = {10.1103/PhysRevB.69.155416}
}

@article{Gatti2011,
  author  = {Gatti, R. and Boioli, F. and Grydlik, M. and Brehm, M. and Groiss, H. and Glaser, M. and Montalenti, F. and Fromherz, T. and Sch{\"a}ffler, F. and Miglio, Leo},
  title   = {Dislocation engineering in {SiGe} heteroepitaxial films on patterned {Si}(001) substrates},
  journal = {Applied Physics Letters},
  volume  = {98},
  number  = {12},
  pages   = {121908},
  year    = {2011},
  doi     = {10.1063/1.3569145}
}

@article{BIOUD2020,
  author  = {Bioud, Youcef A. and Rondeau, Maxime and Boucherif, Abderraouf and Patriarche, Gilles and Drouin, Dominique and Ar{\`e}s, Richard},
  title   = {Effect of sintering germanium epilayers on dislocation dynamics: From theory to experimental observation},
  journal = {Acta Materialia},
  volume  = {200},
  pages   = {608--618},
  year    = {2020},
  doi     = {10.1016/j.actamat.2020.09.047}
}

@article{RODNEY2003,
  author  = {Rodney, D. and {Le Bouar}, Y. and Finel, A.},
  title   = {Phase field methods and dislocations},
  journal = {Acta Materialia},
  volume  = {51},
  number  = {1},
  pages   = {17--30},
  year    = {2003},
  doi     = {10.1016/S1359-6454(01)00379-2}
}

@article{maras,
  author  = {Maras, E. and Trushin, O. and Stukowski, A. and Ala-Nissila, T. and J{\'o}nsson, H.},
  title   = {Global transition path search for dislocation formation in {Ge} on {Si}(001)},
  journal = {Computer Physics Communications},
  volume  = {205},
  pages   = {13--21},
  year    = {2016},
  doi     = {10.1016/j.cpc.2016.04.001}
}

@article{Maras2017,
  author  = {Maras, E. and Pizzagalli, L. and Ala-Nissila, T. and J{\'o}nsson, H.},
  title   = {Atomic scale formation mechanism of edge dislocation relieving lattice strain in a {GeSi} overlayer on {Si}(001)},
  journal = {Scientific Reports},
  volume  = {7},
  number  = {1},
  pages   = {11966},
  year    = {2017},
  doi     = {10.1038/s41598-017-12009-y}
}

@article{Trushin_2016,
  author  = {Trushin, O. and Maras, E. and Stukowski, A. and Granato, E. and Ying, S. C. and J{\'o}nsson, H. and Ala-Nissila, T.},
  title   = {Minimum energy path for the nucleation of misfit dislocations in {Ge/Si}(001) heteroepitaxy},
  journal = {Modelling and Simulation in Materials Science and Engineering},
  volume  = {24},
  number  = {3},
  pages   = {035007},
  year    = {2016},
  doi     = {10.1088/0965-0393/24/3/035007}
}

@book{BulatovCai2006,
  author    = {Bulatov, Vasily V. and Cai, Wei},
  title     = {Computer Simulations of Dislocations},
  series    = {Oxford Series on Materials Modelling},
  volume    = {3},
  publisher = {Oxford University Press},
  address   = {Oxford},
  year      = {2006},
  isbn      = {9780198526148}
}

@article{ZepedaRuiz2017,
  author  = {Zepeda-Ruiz, Luis A. and Stukowski, Alexander and Oppelstrup, Tomas and Bulatov, Vasily V.},
  title   = {Probing the limits of metal plasticity with molecular dynamics simulations},
  journal = {Nature},
  volume  = {550},
  number  = {7677},
  pages   = {492--495},
  year    = {2017},
  doi     = {10.1038/nature23472}
}

@article{Marzegalli2005APL,
  author  = {Marzegalli, Anna and Montalenti, Francesco and Miglio, Leo},
  title   = {Stability of shuffle and glide dislocation segments with increasing misfit in {Ge/Si}$_{1-x}${Ge}$_{x}$(001) epitaxial layers},
  journal = {Applied Physics Letters},
  volume  = {86},
  number  = {4},
  pages   = {041912},
  year    = {2005},
  doi     = {10.1063/1.1856145}
}

@article{Barbisan2022,
  author  = {Barbisan, Luca and Marzegalli, Anna and Montalenti, Francesco},
  title   = {Atomic-scale insights on the formation of ordered arrays of edge dislocations in {Ge/Si}(001) films via molecular dynamics simulations},
  journal = {Scientific Reports},
  volume  = {12},
  number  = {1},
  pages   = {3235},
  year    = {2022},
  doi     = {10.1038/s41598-022-07206-3}
}

@article{Luis25,
  author  = {Mart{\'\i}n-Encinar, Luis and Marqu{\'e}s, Luis A. and Santos, Iv{\'a}n and Pelaz, Lourdes},
  title   = {Atomistic study of dislocation formation during {Ge} epitaxy on {Si}},
  journal = {Applied Surface Science},
  volume  = {715},
  pages   = {164547},
  year    = {2026},
  doi     = {10.1016/j.apsusc.2025.164547}
}

@article{Godet2009,
  author  = {Godet, Julien and Hirel, Pierre and Brochard, Sandrine and Pizzagalli, Laurent},
  title   = {Dislocation nucleation from surface step in silicon: The glide set versus the shuffle set},
  journal = {Physica Status Solidi (a)},
  volume  = {206},
  pages   = {1885--1891},
  year    = {2009}
}

@misc{zhang2018,
  author  = {Zhang, Xiaohan and Cai, Wei},
  title   = {Critical strain for surface nucleation of dislocations in silicon},
  year    = {2018},
  note    = {arXiv:1806.01974}
}

@article{Godet2004,
  author  = {Godet, J. and Pizzagalli, L. and Brochard, S. and Beauchamp, P.},
  title   = {Theoretical study of dislocation nucleation from simple surface defects in semiconductors},
  journal = {Physical Review B},
  volume  = {70},
  pages   = {054109},
  year    = {2004},
  doi     = {10.1103/PhysRevB.70.054109}
}

@article{lammps,
  author  = {Thompson, A. P. and Aktulga, H. M. and Berger, R. and Bolintineanu, D. S. and Brown, W. M. and Crozier, P. S. and {in 't Veld}, P. J. and Kohlmeyer, A. and Moore, S. G. and Nguyen, T. D. and Shan, R. and Stevens, M. J. and Tranchida, J. and Trott, C. and Plimpton, S. J.},
  title   = {{LAMMPS} -- a flexible simulation tool for particle-based materials modeling at the atomic, meso, and continuum scales},
  journal = {Computer Physics Communications},
  volume  = {271},
  pages   = {108171},
  year    = {2022},
  doi     = {10.1016/j.cpc.2021.108171}
}

@article{Li2025,
  author  = {Li, Huyang and Meng, Xiangli and Jing, Yuhang and Cong, Lingzhi and Zhang, Xin and Zhao, Junqing and Sun, Yi and Li, Weiqi and Yan, Jihong and Yang, Jianqun and Li, Xingji},
  title   = {Primary radiation damage in {Si}$_{1-x}${Ge}$_{x}$ alloys: Molecular dynamics study with machine-learning interatomic potential},
  journal = {Computational Materials Science},
  volume  = {246},
  pages   = {113484},
  year    = {2025},
  doi     = {10.1016/j.commatsci.2024.113484}
}

@article{Morrow2022,
  author  = {Morrow, Joe D. and Deringer, Volker L.},
  title   = {Indirect learning and physically guided validation of interatomic potential models},
  journal = {The Journal of Chemical Physics},
  volume  = {157},
  number  = {10},
  pages   = {104105},
  year    = {2022},
  doi     = {10.1063/5.0099929}
}

@article{sw,
  author  = {Stillinger, Frank H. and Weber, Thomas A.},
  title   = {Computer simulation of local order in condensed phases of silicon},
  journal = {Physical Review B},
  volume  = {31},
  pages   = {5262--5271},
  year    = {1985},
  doi     = {10.1103/PhysRevB.31.5262}
}

@article{balamane,
  author  = {Balamane, H. and Halicioglu, T. and Tiller, W. A.},
  title   = {Comparative study of silicon empirical interatomic potentials},
  journal = {Physical Review B},
  volume  = {46},
  pages   = {2250--2279},
  year    = {1992},
  doi     = {10.1103/PhysRevB.46.2250}
}

@article{swp,
  author  = {Posselt, M. and Gabriel, A.},
  title   = {Atomistic simulation of amorphous germanium and its solid phase epitaxial recrystallization},
  journal = {Physical Review B},
  volume  = {80},
  pages   = {045202},
  year    = {2009},
  doi     = {10.1103/PhysRevB.80.045202}
}

@article{gilmergrabow,
  author  = {Grabow, Marcia H. and Gilmer, George H.},
  title   = {Thin film growth modes, wetting and cluster nucleation},
  journal = {Surface Science},
  volume  = {194},
  number  = {3},
  pages   = {333--346},
  year    = {1988},
  doi     = {10.1016/0039-6028(88)90858-8}
}

@article{luis2023,
  author  = {Mart{\'\i}n-Encinar, Luis and Marqu{\'e}s, Luis Alberto and Santos, Iv{\'a}n and L{\'o}pez, Pedro and Pelaz, Lourdes},
  title   = {Concurrent characterization of surface diffusion and intermixing of {Ge} on {Si}: A classical molecular dynamics study},
  journal = {Advanced Theory and Simulations},
  volume  = {6},
  number  = {5},
  pages   = {2200848},
  year    = {2023},
  doi     = {10.1002/adts.202200848}
}

@article{tersoffmc,
  author  = {Tersoff, J.},
  title   = {Modeling solid-state chemistry: Interatomic potentials for multicomponent systems},
  journal = {Physical Review B},
  volume  = {39},
  pages   = {5566--5568},
  year    = {1989},
  doi     = {10.1103/PhysRevB.39.5566}
}

@article{Stukowski_2010,
  author  = {Stukowski, Alexander},
  title   = {Visualization and analysis of atomistic simulation data with {OVITO}--the {Open Visualization Tool}},
  journal = {Modelling and Simulation in Materials Science and Engineering},
  volume  = {18},
  number  = {1},
  pages   = {015012},
  year    = {2010},
  doi     = {10.1088/0965-0393/18/1/015012}
}

@article{LiuLagally1996,
  author  = {Liu, Feng and Lagally, M. G.},
  title   = {Interplay of stress, structure, and stoichiometry in {Ge}-covered {Si}(001)},
  journal = {Physical Review Letters},
  volume  = {76},
  pages   = {3156--3159},
  year    = {1996},
  doi     = {10.1103/PhysRevLett.76.3156}
}

@article{Lagally1994,
  author  = {Chen, Xun and Wu, Fang and Zhang, Zhenyu and Lagally, M. G.},
  title   = {Vacancy-vacancy interaction on {Ge}-covered {Si}(001)},
  journal = {Physical Review Letters},
  volume  = {73},
  number  = {6},
  pages   = {850--853},
  year    = {1994},
  doi     = {10.1103/PhysRevLett.73.850}
}

@article{BOLKHOVITYANOV2013,
  author  = {Bolkhovityanov, Yu. B. and Deryabin, A. S. and Gutakovskii, A. K. and Sokolov, L. V.},
  title   = {Mechanism of induced nucleation of misfit dislocations in the {Ge}-on-{Si}(001) system and its role in the formation of the core structure of edge misfit dislocations},
  journal = {Acta Materialia},
  volume  = {61},
  number  = {2},
  pages   = {617--621},
  year    = {2013},
  doi     = {10.1016/j.actamat.2012.09.082}
}

@article{BOLKHOVITYANOV2010,
  author  = {Bolkhovityanov, Yu. B. and Deryabin, A. S. and Gutakovskii, A. K. and Sokolov, L. V.},
  title   = {Specific features of formation and propagation of 60$^{\circ}$ and 90$^{\circ}$ misfit dislocations in {Ge}$_{x}${Si}$_{1-x}$/{Si} films with $x>0.4$},
  journal = {Journal of Crystal Growth},
  volume  = {312},
  number  = {21},
  pages   = {3080--3084},
  year    = {2010},
  doi     = {10.1016/j.jcrysgro.2010.07.041}
}

@misc{NoteAmorph,
  note = {We also tested amorphous hemispheres without atom removal. These regions rapidly expanded during annealing, forming a small surface bump owing to the lower density of {$a$}-Ge compared with {$c$}-Ge, but the results were similar to those obtained with 5\% of the atoms removed.}
}

@misc{NoteVac,
  note = {We also tested samples in which vacancies were randomly introduced within the whole Ge film. The created vacancies were annihilated on the surface, remained in their initial positions, or aggregated into small vacancy clusters, but we did not observe the nucleation of dislocations in any case.}
}

@article{Thompson2009,
  author  = {Thompson, Aidan P. and Plimpton, Steven J. and Mattson, William},
  title   = {General formulation of pressure and stress tensor for arbitrary many-body interaction potentials under periodic boundary conditions},
  journal = {The Journal of Chemical Physics},
  volume  = {131},
  pages   = {154107},
  year    = {2009},
  doi     = {10.1063/1.3245303}
}

@article{Kelsall2021,
  author  = {Kelsall, Liam C. and Pe{\~n}a-Alvarez, Miriam and Martinez-Canales, Miguel and Binns, Jack and Pickard, Chris J. and Dalladay-Simpson, Philip and Howie, Ross T. and Gregoryanz, Eugene},
  title   = {High-temperature phase transitions in dense germanium},
  journal = {The Journal of Chemical Physics},
  volume  = {154},
  number  = {17},
  pages   = {174702},
  year    = {2021},
  doi     = {10.1063/5.0047359}
}

\clearpage

\makeatletter
\def\maketitle{%
\@author@finish
\let\SM@label\label \let\label\@gobble
\title@column\titleblock@produce
\let\label\SM@label
\suppressfloats[t]}
\makeatother

\setcounter{page}{1}\renewcommand{\thepage}{S\arabic{page}}
\setcounter{section}{0}\renewcommand{\thesection}{S\arabic{section}}
\setcounter{table}{0}\renewcommand{\thetable}{S\arabic{table}}
\setcounter{figure}{0}\renewcommand{\thefigure}{S\arabic{figure}}
\setcounter{equation}{0}\renewcommand{\theequation}{S\arabic{equation}}
\renewcommand{\theHsection}{S\arabic{section}}
\renewcommand{\theHtable}{S\arabic{table}}
\renewcommand{\theHfigure}{S\arabic{figure}}
\renewcommand{\theHequation}{S\arabic{equation}}

\title{\texorpdfstring{\hrule\vspace{1cm} SUPPLEMENTARY MATERIAL \\\vspace{1cm}\hrule\vskip0pt\vspace{1.cm} Surface defect-driven nucleation of dislocations in coherent Ge films on Si(001): A classical molecular dynamics study}{Supplementary Material: Surface defect-driven nucleation of dislocations in coherent Ge films on Si(001): A classical molecular dynamics study}}

\maketitle
\onecolumngrid

\section{Amorphous}

\begin{figure}[htb!]
   \centering
   \includegraphics[width=\textwidth]{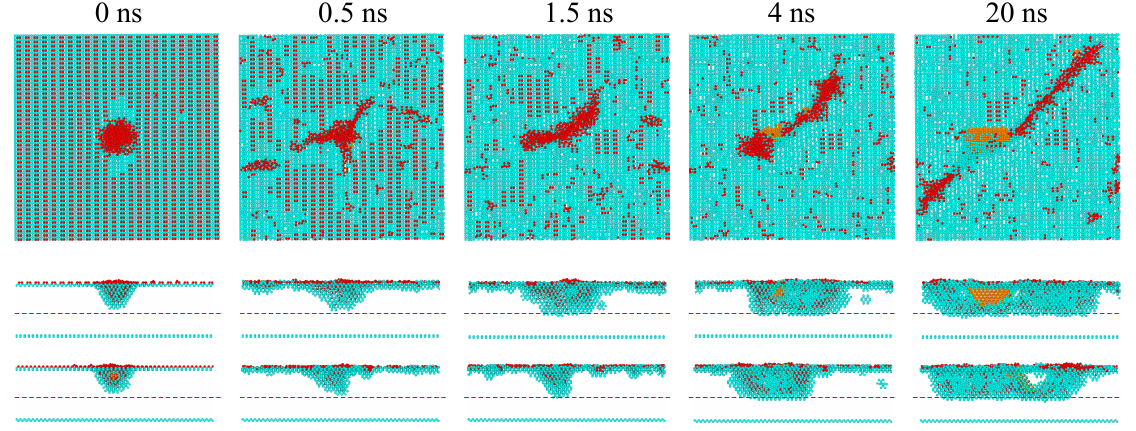}
   \caption{Snapshots taken during the annealing at 1000 K of a sample consisting of 20 Ge MLs coherently grown on Si, where we created an amorphous hemispherical region of radius 18$\textup{~\AA}$ centered on the surface. Atoms are colored according to their local structure: cubic diamond up to \nth{1} or \nth{2} neighbors (\protect\includegraphics[height=1.5ex]{./lightblue.png}), hexagonal diamond (\protect\includegraphics[height=1.5ex]{./orange.png}), and \textit{other} (\protect\includegraphics[height=1.5ex]{./red.png}) (perfect cubic diamond atoms are not shown). Upper panels show top views, while middle and bottom panels show $XZ$ and $YZ$ side views, respectively. Dark blue, light green and red lines indicate dislocations with (a/2) $\langle 110\rangle$, (a/6) $\langle 112\rangle$ and several classes (e.g. (a/4) $\langle 141\rangle$ and (a/12) $\langle 111\rangle$) of Burgers vectors, respectively. Horizontal red dashed lines indicate the position of the Ge/Si interface.}
   \label{fig:ch5:example:amorf}
\end{figure}

\newpage

\section{Vacancies}

\begin{figure}[htb!]
   \centering
   \includegraphics[width=\textwidth]{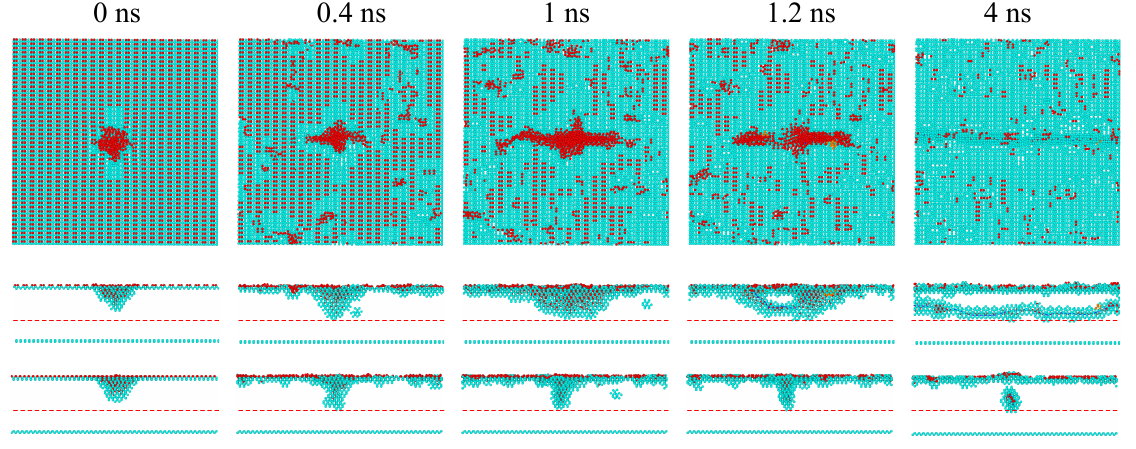}
   \caption{Snapshots taken during the annealing at 1000 K of a sample consisting of 20 Ge MLs coherently grown on Si, where we generated a local vacancy density of 20\% in a hemispherical region of radius 18$\textup{~\AA}$ centered on the surface. Atoms are colored according to their local structure: cubic diamond up to \nth{1} or \nth{2} neighbors (\protect\includegraphics[height=1.5ex]{./lightblue.png}), hexagonal diamond (\protect\includegraphics[height=1.5ex]{./orange.png}), and \textit{other} (\protect\includegraphics[height=1.5ex]{./red.png}) (perfect cubic diamond atoms are not shown). Upper panels show top views, while middle and bottom panels show $XZ$ and $YZ$ side views, respectively. Dark blue lines indicate dislocations with (a/2) $\langle 011\rangle$ Burgers vector. Horizontal red dashed lines indicate the position of the Ge/Si interface.}
   \label{fig:ch5:example:vac}
\end{figure}

\section{Cavity}

\begin{figure}[htb!]
   \centering
   \includegraphics[width=\textwidth]{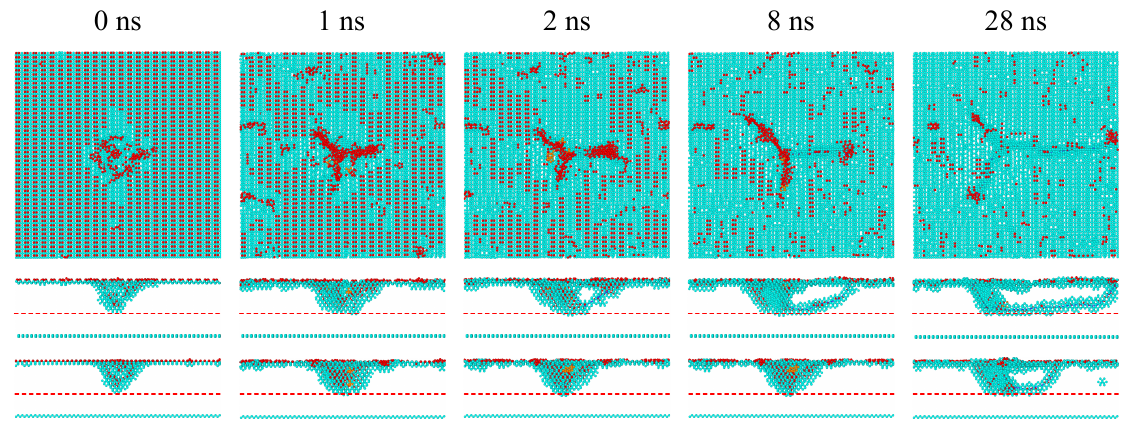}
   \caption{Snapshots taken during the annealing at 1000 K of a sample consisting of 20 Ge MLs coherently grown on Si, where we introduced a hemispherical cavity of radius 18$\textup{~\AA}$ centered on the surface. Atoms are colored according to their local structure: cubic diamond up to \nth{1} or \nth{2} neighbors (\protect\includegraphics[height=1.5ex]{./lightblue.png}), hexagonal diamond (\protect\includegraphics[height=1.5ex]{./orange.png}), and \textit{other} (\protect\includegraphics[height=1.5ex]{./red.png}) (perfect cubic diamond atoms are not shown). Upper panels show top views, while middle and bottom panels show $XZ$ and $YZ$ side views, respectively. Dark blue lines indicate dislocations with (a/2) $\langle 011\rangle$ Burgers vector. Horizontal red dashed lines indicate the position of the Ge/Si interface. }
   \label{fig:ch5:example:cavity}
\end{figure}

\end{document}